\documentclass[11pt,a4paper]{article}
\ifdefined\pdfsuppressptexinfo\pdfsuppressptexinfo=-1\relax\fi
\usepackage[T1]{fontenc}
\usepackage{lmodern}
\usepackage[margin=24mm,top=23mm,bottom=24mm]{geometry}
\usepackage{amsmath,amssymb,amsthm,bm,mathtools}
\usepackage{graphicx,xcolor,booktabs,array}
\usepackage[font=small,labelfont=bf,labelsep=period]{caption}
\usepackage{microtype,needspace}
\usepackage[colorlinks=true,linkcolor=blue!65!black,filecolor=blue!65!black,citecolor=red!70!black,urlcolor=blue!65!black]{hyperref}
\hypersetup{pdftitle={The geometry of an uncertain future sets the cost of common ground},pdfauthor={Mohammad Salahshour}}
\AddToHook{env/theorem/begin}{\samepage}
\AddToHook{env/proposition/before}{\Needspace{13\baselineskip}}
\AddToHook{env/proposition/begin}{\samepage}


\newtheorem{theorem}{Theorem}
\newtheorem{proposition}{Proposition}

\newcommand{\E}{\mathbb E}

\providecommand{\SO}{\mathrm{SO}}
\providecommand{\OO}{\mathrm O}
\providecommand{\lp}{\log_+}

\providecommand{\norm}[1]{\left\lVert#1\right\rVert}

\newcommand{\cgCifarFlipAccOverallPct}{53.39}
\newcommand{\cgCifarFutDeficitPp}{0.13}
\newcommand{\cgCifarMaxDeficitPp}{0.15}
\newcommand{\cgCifarSavingsVsScalarIntPct}{45}
\newcommand{\cgCifarTotalDictSavingsPct}{16.74}
\newcommand{\cgCifarUnionBytesInt}{210}
\newcommand{\cgExactFallbackBytes}{1{,}104}
\newcommand{\cgIncPoolDpktRtwo}{0.858}
\newcommand{\cgIncPoolDrowRtwo}{0.913}
\newcommand{\cgIncPoolTierRtwo}{0.814}
\newcommand{\cgOrthBankSize}{13}
\newcommand{\cgOrthFramesDev}{64}
\newcommand{\cgOrthFramesEval}{256}
\newcommand{\cgOrthIsoCentralGlobalPct}{2.10}
\newcommand{\cgOrthIsoCentralNarrowPct}{0.09}
\newcommand{\cgResAllVhUnifPct}{3.36}
\newcommand{\cgResAllVhVarPct}{1.75}
\newcommand{\cgResArticles}{17{,}840}
\newcommand{\cgResMaxQuadMeanSpreadDeg}{0.61}
\newcommand{\cgResMaxQuadWhSpreadDeg}{7.64}
\newcommand{\cgResMenusTotal}{192}
\newcommand{\cgResSavingsVsObcPct}{42.9}
\newcommand{\cgResTotalDictSavingsVsObcPct}{15.20}
\newcommand{\cgSharedDictBytes}{646}
\newcommand{\cgWosDevTotal}{32{,}890}
\newcommand{\cgWosFlipAccOverallPct}{49.58}
\newcommand{\cgWosMaxDeficitThreePp}{0.143}
\newcommand{\cgWosRefBaMeanPct}{78.93}
\newcommand{\cgWosSavingsVsScalarIntPct}{41}
\newcommand{\cgWosTotalDictSavingsPct}{14.24}
\newcommand{\cgWosUnionBytesInt}{202}
\newcommand{\cgxAnySlopeEight}{28}
\newcommand{\cgxFcBootHi}{0.59}
\newcommand{\cgxFcBootLo}{0.51}
\newcommand{\cgxFcBytesMax}{64}
\newcommand{\cgxFcBytesMin}{58}
\newcommand{\cgxFcEvals}{264}
\newcommand{\cgxFcMaeCalThree}{0.209}
\newcommand{\cgxFcMaeRowThree}{0.205}
\newcommand{\cgxFcMeanDy}{0.55}
\newcommand{\cgxFcMeanPred}{0.49}
\newcommand{\cgxFcPairs}{66}
\newcommand{\cgxFcSharedNotes}{169}
\newcommand{\cgxFcSlope}{1.10}
\newcommand{\cgxFcSlopeRowFrozen}{22.98}
\newcommand{\cgxFoldCentral}{3.7}
\newcommand{\cgxKnownSlopeEight}{13}
\newcommand{\cgxLadImgAware}{2.6}
\newcommand{\cgxLadImgGeneric}{11.8}
\newcommand{\cgxLadImgInformed}{0.02}
\newcommand{\cgxLadLmAware}{1.3}
\newcommand{\cgxLadLmGeneric}{6.3}
\newcommand{\cgxLadLmInformed}{0.04}
\newcommand{\cgxPvAssign}{252}
\newcommand{\cgxReuseEightBytes}{292}
\newcommand{\cgxReuseKnownGeneric}{70.9}
\newcommand{\cgxReuseKnownTuned}{85.7}
\newcommand{\cgxReuseLaterFull}{89.9}
\newcommand{\cgxReuseLaterGeneric}{78.8}
\newcommand{\cgxReuseLaterTuned}{48.1}
\newcommand{\cgxReusePairs}{12}
\newcommand{\cgxReuseTunedBytes}{189}
\newcommand{\cgxRoundBitsPerHalving}{29}

\begin{document}
\begin{center}
{\LARGE\bfseries The geometry of an uncertain future\\[2pt] sets the cost of common ground\par}
\vspace{9pt}
{\large Mohammad Salahshour$^{1,2,3,\ast}$\par}
\vspace{2pt}
{\small
$^{1}$\, Department of Collective Behavior, Max Planck Institute of Animal Behavior, Konstanz, Germany\\
$^{2}$\, Centre for the Advanced Study of Collective Behaviour, University of Konstanz, Konstanz, Germany\\
$^{3}$\, Department of Biology, University of Konstanz, Konstanz, Germany\\
$^{\ast}$\, Correspondence: \href{mailto:salahshour.mohammad@gmail.com}{\nolinkurl{salahshour.mohammad@gmail.com}}\par}
\end{center}
\vspace{2pt}

\begin{abstract}
\noindent When two systems represent the same data differently, a translation gives them common ground. How much of that translation they must store can depend on questions they never have to answer. Here we show that a translation compressed for known questions may not support later ones. In image networks, a translation compressed for five yes-or-no questions yielded 48\% balanced accuracy on five later ones, compared with 90\% without compression and 50\% for random guessing. We prove in a model that the leading storage cost per halving of the error grows linearly with dimension when the next question is known and quadratically when its direction is unrestricted. With partial knowledge, this cost rises in steps as the tolerance falls below successive scaled widths. Between trained networks, storing only what a list of possible questions required took 41--45\% fewer bytes than uniformly quantizing the full translation under the same accuracy criterion.
\end{abstract}
\par\medskip\noindent\ignorespaces
What one system learns may need to be translated before another can use it. Laboratories, for example, often use different conventions to record the same measurements. Likewise, neural networks trained separately on the same data can develop their own coordinate systems. A translation between those coordinates lets them cooperate. In conversation, speakers need not spell out every assumption they treat as shared. They can draw on this \emph{common ground}~\cite{Clark1991,Stalnaker2002}. A stored translation between private coordinate systems~\cite{Salahshour2026gauge} plays a similar role for the two laboratories. They can compare new results without having to reconcile their conventions each time. We call the part of the translation the parties retain for later use their \emph{common ground}.

\begin{figure}[t]
\centering
\includegraphics[width=\linewidth]{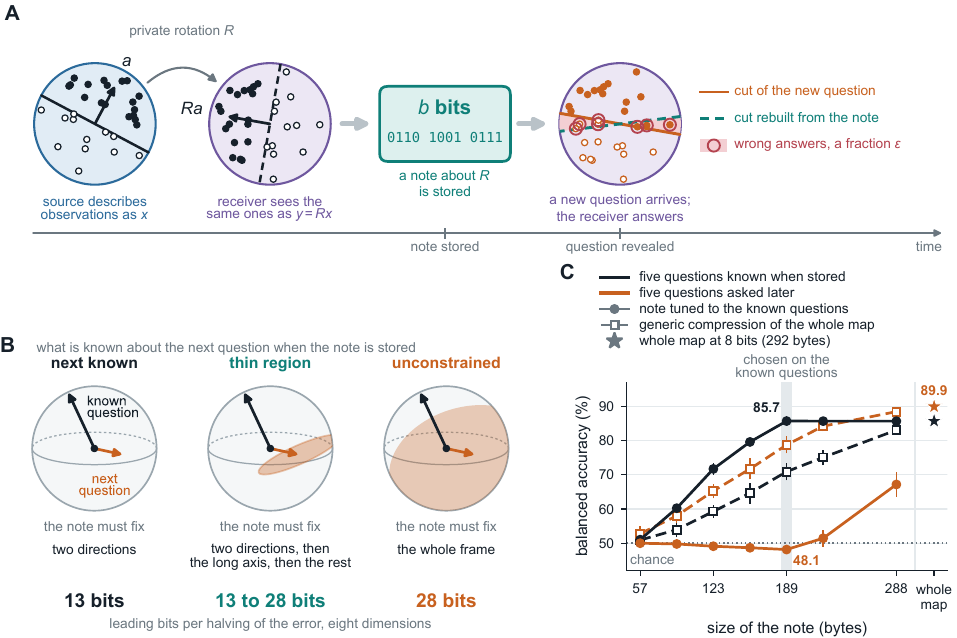}
\caption{\textbf{A translation must be stored before the question it will serve is known, and a note tuned to known questions can fail the next ones.} \textbf{A} The setting. A source describes each observation as a point $x$ (dots, left disc), and a receiver sees the same observations in rotated coordinates, $y=Rx$ (second disc). A yes-or-no question is a cut through the observations with normal direction $a$, and filled and open dots mark the two answers. In the receiver's coordinates, the cut has normal $Ra$, which the receiver cannot locate without knowing $R$ (dashed). A note of $b$ bits about $R$ is stored (teal box). When a new question arrives (orange cut, right disc), the receiver answers with the cut rebuilt from the note (teal, dashed). Observations between the two cuts are answered wrongly (shaded wedge, ringed dots), and their fraction is the error $\varepsilon$. \textbf{B} Three states of advance knowledge about the direction of the next question (orange) relative to the known question (black arrow), drawn on a sphere. The numbers are the leading bits per halving of the error that Theorem~\ref{thm:staircase} gives in eight dimensions. For a thin region whose widest axis is narrower than a hemisphere, the slope rises from 13 to 28 as the precision increases, one axis at a time. \textbf{C} Image networks. Balanced accuracy of the receiver on five questions known when the note was stored (black) and on five questions introduced later (orange), against the size of the note, for a note tuned to the known questions (filled circles, solid), generic compression of the whole map (open squares, dashed), and the whole map at eight bits per entry, \cgxReuseEightBytes{} bytes (stars, separate column). Points are means over \cgxReusePairs{} independently trained pairs of networks evaluated on 10,000 test images, and bars are 95\% $t$ intervals. The shaded band marks the \cgxReuseTunedBytes{}-byte note chosen on the known questions. The dotted line is the chance level of 50\%.}
\label{fig:problem}
\end{figure}

How much of the translation to retain is a difficult choice. The number of bits needed to store a full translation grows with the dimension of the latent spaces. Yet the parties must decide what to keep before they know which future questions the translation will serve (Fig.~\ref{fig:problem}A).

Machine learning now meets this situation routinely. Networks trained separately can be connected through simple learned maps~\cite{Lenc2015,Bansal2021,Csiszarik2021} or communicate through relative representations~\cite{Moschella2023}. Even when their representations converge~\cite{Huh2024,Kornblith2019}, connecting one model to another can require a fitted map~\cite{Mai2026}. On a fixed task, several senders can coordinate which distinctions they convey~\cite{Salahshour2026babel}. A stored map, however, may be reused for purposes unforeseen at the time of fitting. A translation trimmed to the questions known today is small and can be inadequate tomorrow. A complete map preserves every distinction, at the cost of storing directions that no question may ever use. How much must be retained when the next question is only partly known?

Information theory has precise answers on both sides of this question. When the function to be computed is fixed, coding for computing gives the required rate~\cite{Orlitsky2001,Doshi2010}. Related results cover families of functions~\cite{Feizi2009} and compression that preserves a declared family of predictions~\cite{Dubois2021}. Side information about which distortions will count can lower description rates~\cite{Martinian2008}, compound and robust formulations put a price on ambiguity about the source distribution~\cite{Malik2024}, and sketching separates guarantees for one query from guarantees for all queries~\cite{Andoni2016}. These results establish that uncertainty about use can cost bits. They leave open the geometry of that cost. If the complexity of the task is held fixed and only the advance knowledge about the next question varies, how does the shape of that knowledge set the smallest translation that can be stored?

We take up this question in two steps. The first is a model in which we can determine the leading storage cost. Two parties, a source and a receiver, describe the same points on a sphere, each in its own coordinates. Their coordinates differ by a rotation, the simplest way in which two descriptions of the same points can differ, and the receiver does not know it. Someone who does know the rotation stores a note about it for the receiver. Later, a yes-or-no question arrives. It is either a question that was known when the note was written or a new one, whose direction was known only to lie within some region (Fig.~\ref{fig:problem}B). Across all possible futures, the two questions are asked with the same frequencies and stand at the same angle to each other, so all futures are equally complex tasks. They differ only in how much was known in advance about the new question. The smallest note that keeps the receiver's rate of wrong answers below a given tolerance then measures the price of what was not known. The second step moves to trained neural networks, where descriptions are not spread evenly over a sphere and translations are not rotations. There we fit translations between pairs of image networks and between pairs of language models, compress them into notes of at most a few hundred bytes, and count the answers that the compression changes.

The leading storage cost follows a staircase. Each axis of the region in which the next question may lie contributes once the tolerated error falls below its scaled width. When the next question is known, the leading cost grows in proportion to the dimension of the descriptions. When nothing is known about its direction, the leading cost grows with the square of the dimension. Two regions with the same diameter can carry very different prices, because the narrower axes of a region count as well as its widest. A simple code with no fitted parameters climbs the same staircase and comes with a guaranteed error at every size. In trained networks, the same reasoning yields a design rule and a forecast. Notes that keep only what a public list of questions can see are considerably smaller than the whole translation stored at one precision, under the same accuracy check. The forecast uses the singular values of that part of the translation, which measure how strongly it acts along each of its principal directions. Lists whose weak directions carry more weight should cost more. In a test between language models at a fixed number of question clusters, with its design and predictions fixed in advance, they did so in every matched pair. Common ground, on this account, is a commitment to possible uses whose cost depends on when those uses become known.

\section{Results}
\subsection{A note tuned to known questions can fail the next ones}
A translation stored today may meet questions that nobody has asked yet. A small experiment shows how a compact note can serve every known question and still fail the ones that come later (Supplementary Note~S10). We trained pairs of small neural networks, independently, to sort the photographs of the CIFAR-10 collection into its ten classes~\cite{Krizhevsky2009}. Each network condenses what a standard pretrained vision model~\cite{He2016} extracts from a photograph into 16 numbers, its code for that photograph, and reads the class from the code. Because the two networks of a pair were trained separately, their codes use different coordinates. A translation fitted on photographs that both networks have seen converts the code of one network, the source, into the coordinates of the other, the receiver. It multiplies the code by a matrix and adds a constant vector. Stored in single precision, this exact translation takes \cgExactFallbackBytes{} bytes. A question is a yes-or-no readout of the receiver that asks whether a photograph shows one particular class. The readout takes a weighted sum of the receiver's 16 coordinates, adds an intercept and answers yes if the result is zero or positive.

Five of the ten questions were known when the translation was compressed into a note, and the other five were introduced afterwards. All ten classes had been used to train the networks, so the later questions are new readouts of familiar classes. We let the known questions determine what to keep. The five known questions read the code along five directions. Among notes built from these directions, we took the smallest whose mean balanced accuracy on the five known questions, measured on validation images, was at most two percentage points below that of the exact translation (Supplementary Note~S10). In all \cgxReusePairs{} independently trained pairs, this was a note of \cgxReuseTunedBytes{} bytes. It keeps the translation along the five directions and drops the rest.

On test photographs, the note answered the known questions as well as the exact translation did, with a balanced accuracy of \cgxReuseKnownTuned{}\%. Balanced accuracy weights the yes and the no cases of a question equally, so guessing gives 50\%. On the later questions, the note reached \cgxReuseLaterTuned{}\%, where the exact translation reached \cgxReuseLaterFull{}\% (Fig.~\ref{fig:problem}C). Nothing in the validation on the known questions pointed to this loss.

The alternatives show the trade-off that has to be made. Compressing the translation to the same \cgxReuseTunedBytes{} bytes without regard to any question gave higher accuracy on the later questions. On the validation images, another note did better on the known questions. Storing every entry of the translation at eight bits, which we call the whole map, took \cgxReuseEightBytes{} bytes and preserved both sets of questions. Keeping only what is known to matter is cheap and fragile, and keeping everything is safe and costs more. The outcome was the same for other choices of the known classes. In an exploratory analysis with the same ten readouts and the same networks, we repeated the choice for each of the \cgxPvAssign{} ways of picking five known classes. In every one, the tuned note answered the later questions below the chance level on average over the pairs (Supplementary Note~S10.6). The rest of the paper asks what lies between the two extremes, and what it costs.

\subsection{The price of not knowing is a staircase}
To separate the cost of not knowing from the cost of the task itself, we need a setting in which every possible future is an equally complex task. The model preserves the geometry of the experiment and removes everything else. A code becomes a point on a sphere, the translation a rotation, and a readout a direction. The source describes an observation as a point $X$ drawn uniformly from the unit sphere in $d$ dimensions. The receiver sees $Y=RX$, where $R$ is a rotation drawn uniformly at random and unknown to the receiver. A question is a direction $a$ and asks on which side of the corresponding cut the observation lies,
\begin{equation}\label{eq:answer}
\operatorname{sign}(a^\top X)=\operatorname{sign}\bigl((Ra)^\top Y\bigr).
\end{equation}
The right-hand side is the same answer in the receiver's coordinates. To give it, the receiver needs $Ra$, the image of the question's direction. A wrong image changes the answer on a fraction of observations equal to the angle of the mistake divided by $\pi$~\cite{Charikar2002} (Fig.~\ref{fig:problem}A).

Someone who knows $R$, the writer, stores a note of $b$ bits before the question is revealed. With probability $1-w$, the question is a known one, $e_1$. With probability $w\leq1/2$, it is a new question at angle $\alpha$ from the known one,
\begin{equation}\label{eq:environment}
a_v=\cos\alpha\,e_1+\sin\alpha\,v .
\end{equation}
The direction $v$ of the novelty is perpendicular to $e_1$ and is not known when the note is written. What is known is a region that contains it (Fig.~\ref{fig:problem}B). The region is an ellipsoidal cap $\mathcal E(\bm\delta)$ around a public direction $v_0$, inside a public space of $p$ dimensions, with widths $1\geq\delta_3\geq\cdots\geq\delta_{p+1}\geq0$ along its $p-1$ other axes (Eq.~\ref{eq:ellipsoid} in Methods). The widths are numbered from 3 because $e_1$ and $v_0$ are directions 1 and 2. A width of zero means that the direction is known along that axis, and widths of one leave it free over a hemisphere. In every possible future, the receiver faces the same known question $e_1$ and one new question $a_v$. Each trial asks one of these questions, with probabilities $1-w$ and $w$, and their directions are always separated by the angle $\alpha$. We vary the widths $\bm\delta$ of the region in which $v$ is known to lie when the note is written. We write $b_{\mathcal E}(\varepsilon;\bm\delta)$ for the smallest number of bits, over all encoders and decoders, with which the receiver errs with probability at most $\varepsilon$ for every $v$ in the region.

\begin{figure}[tp]
\centering
\includegraphics[width=\linewidth]{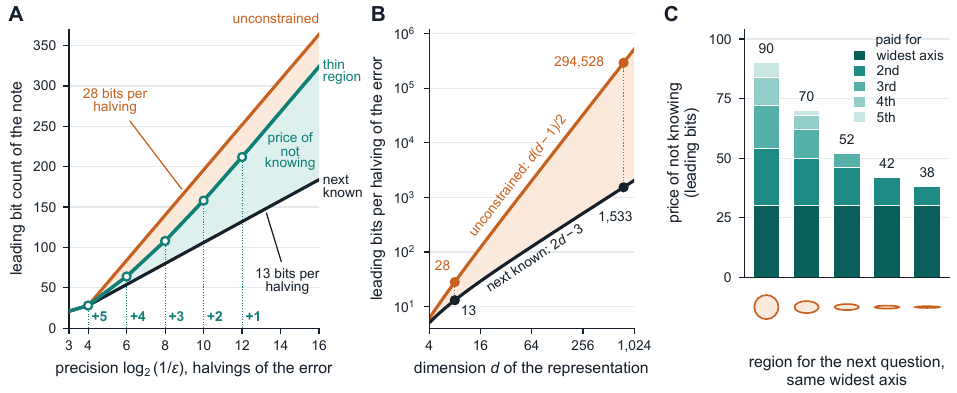}
\caption{\textbf{The bits a note must hold are set by the shape of what is unknown about the next question.} All panels show the leading term of Theorem~\ref{thm:staircase}, without its bounded remainder. Panels A and C use $d=8$ dimensions, a region with $p=7$ and novelty weight $\lambda=2^{-4}$. \textbf{A} Leading bit count against precision, $\log_2(1/\varepsilon)$, starting at $3$ for $\varepsilon=1/8$, when the next question is known (black), when its direction lies in a thin region whose widths fall by a factor of four from one axis to the next ($\delta_j=4^{-(j-3)}$, teal), and when it is unconstrained ($\delta_j=1$, a hemisphere of directions, orange). Open circles mark the precisions at which a further axis of the thin region starts to be charged, and the labels at the bottom give the number of coordinates that each adds. The teal band is the price of not knowing the next question, and the orange band is what knowing the shape of the region saves. \textbf{B} Leading bits per halving of the error at high precision against the dimension $d$, with $p=d-1$, for a known next question ($2d-3$, black) and for an unconstrained one ($d(d-1)/2$, orange). On this logarithmic axis, the height of the shaded band is the ratio of the two. Dots mark $d=8$ and the illustrative value $d=768$. \textbf{C} Leading extra bits over a known next question, the last term of Eq.~\ref{eq:staircase}, at $\varepsilon=2^{-10}$ for five regions that span the same space and have the same widest axis, $\delta_3=1$, and widths $\delta_j=2^{-\beta(j-3)}$ with $\beta=0,1,2,3,4$ from left to right. The outlines below the bars sketch the regions. Shades give the contribution of each axis from the widest to the fifth, and numbers are totals.}
\label{fig:law}
\end{figure}

Write $\lambda=w\sin\alpha$ for the weight of the novelty, which combines how often the new question is asked and how far it departs from the known one, and $\lp z=\log_2\max\{1,z\}$.

\begin{theorem}[Staircase law]\label{thm:staircase}
For rotations in $d\geq2$ dimensions, with or without reflections, every $1\leq p\leq d-1$, and uniformly over all $0\leq w\leq1/2$, all angles $0\leq\alpha\leq\pi/2$, all widths $\bm\delta$ and all tolerances $0<\varepsilon\leq1/8$,
\begin{equation}\label{eq:staircase}
b_{\mathcal E}(\varepsilon;\bm\delta)
={\underbrace{(d-1)\log_2\frac{1}{\varepsilon}}_{\mathclap{\text{known question}}}}
+{\underbrace{(d-2)\lp\frac{\lambda}{\varepsilon}}_{\mathclap{\text{centre of the region}}}}
+{\underbrace{\sum_{j=3}^{m_*}(d-j)\lp\frac{\lambda\delta_j}{\varepsilon}}_{\mathclap{\text{price of not knowing}}}}
+\,O_d(1),
\end{equation}
where $m_*=\min(p+1,d-1)$ and the last term is bounded by a constant that depends only on $d$. A writer who is told $v$ before writing needs only the first two terms.
\end{theorem}

Equation~\ref{eq:staircase} can be read one direction at a time. A direction in $d$ dimensions has $d-1$ free coordinates, a second direction perpendicular to it has $d-2$, and the $j$-th has $d-j$. In the leading term, the image of the known question is needed to precision $\varepsilon$. The centre of the region is needed only once the tolerance is finer than the novelty weight $\lambda$, and axis $j<d$ of the region only once the tolerance is finer than $\lambda\delta_j$. Along an axis whose scaled width $\lambda\delta_j$ lies below the tolerated error, the next question is as good as known to leading order. The slope of the staircase is the number of bits that each halving of the tolerated error costs. As the tolerance tightens, this slope rises in steps, in order of width, with equally wide axes entering together (Fig.~\ref{fig:law}A).

Knowing the next question changes how the cost scales with dimension. At high precision and for $\lambda>0$, each halving of the tolerated error costs, to leading order, $2d-3$ bits when the next question is known and $d(d-1)/2$ bits when its direction is unconstrained in the full space perpendicular to $e_1$ (Fig.~\ref{fig:law}B). The second count is the sum $(d-1)+(d-2)+\cdots+1$ over all directions of a full frame. In eight dimensions the two slopes are \cgxKnownSlopeEight{} and \cgxAnySlopeEight{}. They are leading slopes, and the remainder in Eq.~\ref{eq:staircase}, which depends on $d$, keeps them from being exact bit counts at a particular tolerance.

The diameter of a region does not determine its price. Take regions that span the same space and share the same widest axis. At a tolerance of $2^{-10}$, the leading extra bits they demand differ by more than a factor of two, depending on how quickly their other axes narrow (Fig.~\ref{fig:law}C). Across these regions, the usual measures of the difficulty of a task are all equal. Each future has two questions at the same angle and with the same frequencies, the possible questions span the same space, and the worst-case angle is the same. What sets the price is the shape of what is not known.

The proof combines a covering construction with a lower bound that holds for every encoder and decoder (Methods; Supplementary Notes~S2--S5). The law is proved for this model, and later sections ask what carries over to trained networks.

\subsection{A code that pays only for what might matter}
\begin{figure}[tp]
\centering
\includegraphics[width=\linewidth]{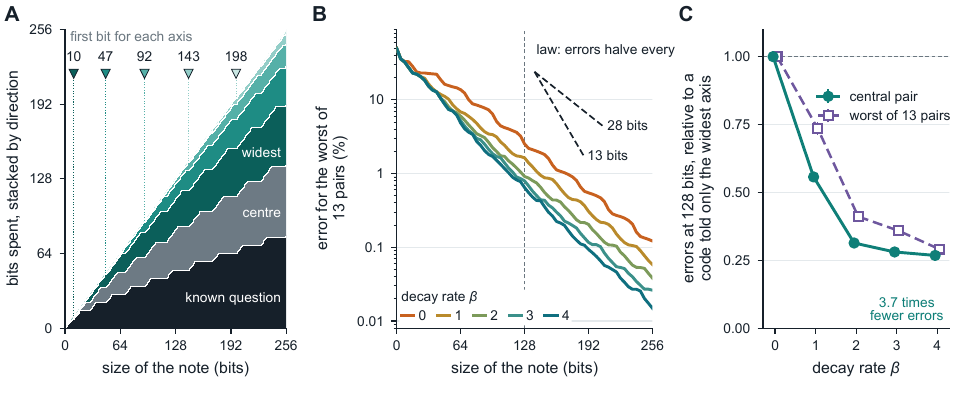}
\caption{\textbf{The angle code allocates its bits in the order of the staircase and gains from the shape of the region.} All panels use $d=8$, $p=7$, $w=1/2$, $\alpha=\pi/4$ and regions with widest axis $\delta_3=1$ and widths $\delta_j=2^{-\beta(j-3)}$. \textbf{A} Bits that the allocation rule of Proposition~\ref{prop:codec} assigns to each direction as the note grows, for $\beta=2$. Bands from bottom to top are the image of the known question, the centre of the region, the widest axis, and the second to fifth axes of the region. Triangles and numbers give the size at which each axis receives its first bit. \textbf{B} Measured error against the size of the note for $\beta=0$ to $4$, on \cgOrthFramesEval{} random rotations. For each of \cgOrthBankSize{} candidate new questions in the region, the error on the pair formed with the known question, each asked half the time, is averaged over the rotations, and the largest of these averages is plotted. The candidates are a finite set, so this is not the supremum over the whole region. Dashed guides, placed at an arbitrary height, show the leading slopes that Theorem~\ref{thm:staircase} gives when the direction is unconstrained (28 bits per halving) and when it is known (13 bits). The vertical line marks 128 bits. \textbf{C} Error at 128 bits relative to a version of the code that is given only the widest axis and therefore treats every region as round, for the central pair (the known question paired with the question at the centre, filled circles) and the worst of the \cgOrthBankSize{} pairs (open squares). Bars are 95\% paired bootstrap intervals over rotations and are smaller than most markers. The dashed line marks equal error.}
\label{fig:code}
\end{figure}

Theorem~\ref{thm:staircase} gives the minimum length of a note up to a bounded error. A simple coding scheme, the \emph{angle code}, comes within a constant number of bits of that minimum. The constant depends only on the dimension (Fig.~\ref{fig:code}). It writes the part of the rotation that the questions can see as a sequence of directions. First comes the image of the known question, then that of the centre of the region, then that of each axis in order of width. Each direction is written as angles, and each angle is rounded to one of $2^{k}$ equal steps.

\begin{proposition}[A code with a computable guarantee]\label{prop:codec}
Let $\widehat R$ be the rotation the receiver reconstructs from the rounded angles in the note, with $k_i$ bits assigned to angle $i$. For every $R\in\SO(d)$ and every $v\in\mathcal E(\bm\delta)$, the probability that using $\widehat R$ gives a different yes-or-no answer from using $R$, averaged over $X$ and the choice of question, is at most
\begin{equation}\label{eq:finite-bound}
U_{\bm\delta}(\mathbf k)=\frac14\sum_i s_i\,\ell_i\,2^{-k_i},
\end{equation}
where $\ell_i\in\{\pi,2\pi\}$ is the range of angle $i$, and $s_i\in\{1,\lambda,\lambda\delta_3,\ldots\}$ is the scale of the direction it belongs to (the weight of rounding error in this angle in the bound on the probability of a wrong answer). Giving each successive bit to the angle with the largest current term minimizes $U_{\bm\delta}$ over all ways of dividing a budget.
\end{proposition}

Each term in Eq.~\ref{eq:finite-bound} bounds the contribution of one angle and halves with each additional bit assigned to it. The bound has no fitted parameter, and the allocation that minimizes it reproduces the staircase. An axis receives its first bit when one of its angles has the largest remaining term in Eq.~\ref{eq:finite-bound} (Fig.~\ref{fig:code}A). When reflections are allowed and the region spans every remaining direction, one further bit that records the determinant restores the bound (Supplementary Proposition~S1).

We tested the angle code on \cgOrthFramesEval{} random rotations in eight dimensions that played no part in its design (Supplementary Note~S8 and Supplementary Fig.~S1). Among regions with the same widest axis, a thinner region never had the higher measured error at any tested size of the note. For the round region, the error halved about every \cgxRoundBitsPerHalving{} bits between 128 and 256 bits, close to the leading slope of \cgxAnySlopeEight{} (Fig.~\ref{fig:code}B). Knowing the shape of the region lowered the error. We compared the angle code with a version that is given only the widest axis and therefore treats every region as round. For a note of 128 bits and the fastest narrowing of the widths, the mean error on the central pair was \cgxFoldCentral{} times smaller with the angle code (Fig.~\ref{fig:code}C).

\subsection{From spheres to trained networks: store what the questions can see}
The sphere fixes the complexity of the task so that the leading storage law can be derived. Trained networks allow no such control. There we use the law as a guide to design and as a source of predictions. The experiments are not a test of Eq.~\ref{eq:staircase} itself, because the correspondence between the model and a trained network is an analogy (Table~\ref{tab:bridge}).

\begin{table}[!htb]
\centering\small
\caption{\textbf{What corresponds to what.} The parts of the model and their counterparts in the experiments with trained networks. The correspondence is an analogy that guides design and prediction.}
\label{tab:bridge}
\begin{tabular}{@{}>{\raggedright\arraybackslash}p{0.34\linewidth}>{\raggedright\arraybackslash}p{0.60\linewidth}@{}}
\toprule
Model & Trained networks \\
\midrule
point on the sphere & code of 16 numbers that a network assigns to an input \\
rotation $R$ & fitted translation $T$, a matrix and a constant vector \\
direction of a question & normal of a yes-or-no readout \\
region for the next question & public list of questions that may be asked \\
widths $\delta_j$ of the region & singular values of the whitened question matrix $M_{\mathrm{wh}}$ of the list, with source coordinates transformed to have unit mean square in every direction (Eq.~\ref{eq:whitened}) \\
tolerance $\varepsilon$ & accuracy check on held-out inputs \\
note of $b$ bits & note of a set number of bytes \\
\bottomrule
\end{tabular}
\end{table}

Trained networks depart from the model in ways that shape what follows. Their codes vary more along some directions than along others. Their translation is not a rotation, and it serves a finite public list of questions whose cuts need not pass through the centre. A changed answer need not be a wrong one.

Uneven codes determine how the error of a note should be measured. Every question about a photograph uses the same 16 estimated receiver readings. In the storage study, one question asks whether the photograph shows an airplane, automobile, bird, cat or deer. The answer is yes if a weighted sum of the readings plus an intercept is nonnegative. We fit the weights and intercept for each question on labelled receiver codes. The weights for the $h$ listed questions form the rows of $H$. Let $x$ be the code of an input in the source network with a 1 appended, so that the constant vector of the translation is part of $T$. Question $j$ has score $s_j$, entry $j$ of $HTx$ plus its fitted intercept. Define the whitened question matrix
\begin{equation}\label{eq:whitened}
M_{\mathrm{wh}}=D_\sigma^{-1}\,W^{1/2}\,H\,T\,C^{1/2},
\end{equation}
where $C=\E[xx^\top]$ is the second-moment matrix of $x$ (each entry averages a product of two coordinates), $D_\sigma$ holds the root-mean-square size $\sigma_j$ of each score, and $W$ holds the frequency $w_j$ with which each question is asked. The matrix $M_{\mathrm{wh}}$ has one row per listed question, written in whitened source coordinates $C^{-1/2}x$. The receiver recovers approximate score rows either directly from the note or as $H\widehat T$ from the reconstructed translation $\widehat T$. With the same intercepts and scaling, these give scores $\hat s_j$ and a matrix $\widehat M_{\mathrm{wh}}$ satisfying
\begin{equation}\label{eq:parseval}
\sum_{j=1}^{h} w_j\,\frac{\E\bigl[(\hat s_j-s_j)^2\bigr]}{\sigma_j^{2}}=\bigl\lVert\widehat M_{\mathrm{wh}}-M_{\mathrm{wh}}\bigr\rVert_F^{2}.
\end{equation}
The error of the scores, in units of their typical size and weighted by how often each question is asked, is the squared distance between two matrices. Suppose any set of test inputs (held-out photographs or articles) is at most a fixed multiple as likely as under the source distribution. If the probability that a normalized test score falls within $t$ of zero grows at most linearly with $t$ for each question, a constant times the cube root of this squared distance bounds the question-weighted probability of a changed answer (Supplementary Propositions~S3 and~S4). The singular values of $M_{\mathrm{wh}}$ therefore take the part that the widths $\delta_j$ played on the sphere. The widths measure how far a possible question extends along each axis, the singular values how strongly the listed scores respond along each singular direction. Dropping such directions costs at least the sum of their squared singular values in squared score error. Directions with large singular values are expensive to drop. Those with the smallest, the weak end of the spectrum, are cheap to drop or to store coarsely. The notes selected in the reserve study and in the test at a fixed number of clusters, both described below, keep principal directions of the list (the right singular vectors of $W^{1/2}H$) and can omit weak directions. These need not coincide with the singular directions of $M_{\mathrm{wh}}$, and the error of a note also depends on its rounding.

\begin{figure}[tp]
\centering
\includegraphics[width=\linewidth]{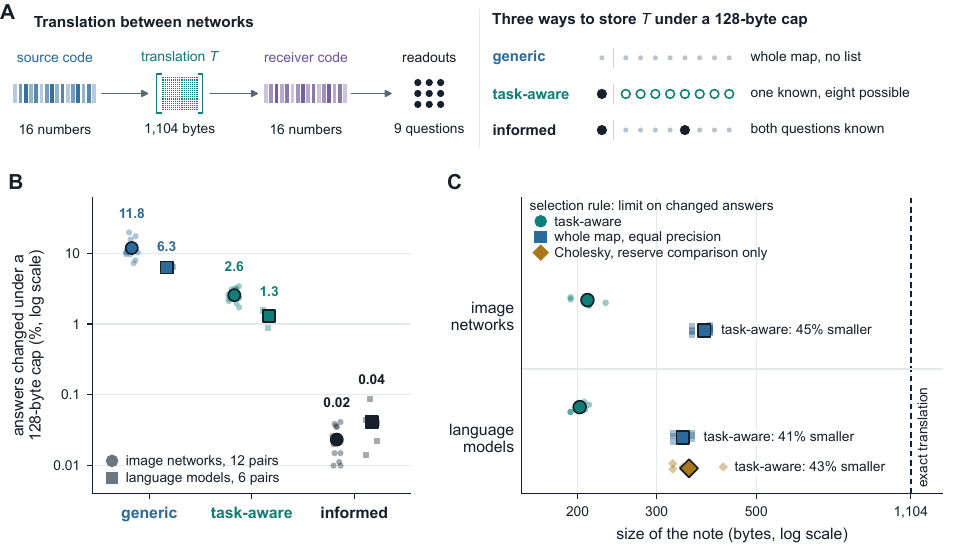}
\caption{\textbf{Task-aware notes change fewer answers under a common storage cap and require fewer bytes than equal-precision whole maps under the same accuracy check.} \textbf{A} The learned setting. A source network encodes an input as 16 numbers, a fitted translation $T$ carries them into the coordinates of a receiver, and the receiver answers nine listed yes-or-no questions. The exact translation takes \cgExactFallbackBytes{} bytes. Three kinds of note are compared under a 128-byte cap, and the informed note is written with the later question known in advance. \textbf{B} Answers changed relative to the exact translation under the 128-byte cap, averaged with equal weight over the known question and the later question and then over the eight possible later questions, for generic, task-aware and informed notes. Small markers are pairs of networks, large markers and numbers are means, circles are image networks on 5,000 unseen CIFAR-10 images (12 pairs) and squares are language models on Web of Science abstracts (6 ordered pairs of three models). \textbf{C} Size of the note that the selection rule proposed on calibration data and that the accuracy check then accepted, for task-aware notes (circles) and for the whole map stored at equal precision in every entry (squares). A rejected proposal would have been replaced by the exact translation (dashed line), and none was rejected. Diamonds show a whole map quantized by the Cholesky method of ref.~\cite{GPTQ2023}, compared on articles held in reserve under the same selection rule without the finite-pool accuracy check. Small markers are pairs and large markers are means, and the percentages give how much smaller the mean task-aware note is than the mean whole map in the same row. Further families of notes and selection rules are in Supplementary Tables~S5, S7, S8 and~S10.}
\label{fig:learned}
\end{figure}

A public list suggests the design. When the questions that may be asked come from a public list, the receiver uses the translation only through the product $HT$, which has $h(d+1)$ numbers where $T$ has $d(d+1)$. We choose a task-aware note on calibration data. The candidates include generic notes of the whole map and notes that encode only $HT$. We compare the selected note with two other kinds of note (Fig.~\ref{fig:learned}A). Generic notes compress the whole map without the list. Informed notes are written by someone who knows the later question in advance and still has to serve both it and the known question.

We ran the comparison in two settings (Supplementary Notes~S11 and~S12). The first uses a separate set of twelve image-network pairs with the same architecture as the networks in Fig.~\ref{fig:problem}C, with nine public questions that each separate five classes from the other five. The second connects three pretrained language models of different sizes, SmolLM2-135M~\cite{SmolLM2025}, Qwen2.5-0.5B and Qwen2.5-1.5B~\cite{Qwen2025}, in all six ordered pairs. Each model reads the abstract of a scientific article from Web of Science~\cite{Kowsari2017,WOSdata}. Its internal state, averaged over the text of the abstract and projected to 16 numbers, serves as the code (Methods). Every abstract belongs to one of seven disciplines, such as computer science, psychology or biochemistry, and each of nine public questions asks which of two groups of disciplines an abstract belongs to. In both settings, all nine questions are public when the note is stored. One is fixed, and the identity of its partner among the other eight is unknown. The two are asked equally often, as in the model, and results are averaged over the eight possible later questions.

Under a 128-byte cap, the three kinds of note form a ladder (Fig.~\ref{fig:learned}B). Relative to the exact translation, generic notes changed \cgxLadImgGeneric{}\% of the receiver's answers in the image setting and \cgxLadLmGeneric{}\% between language models. Task-aware notes changed \cgxLadImgAware{}\% and \cgxLadLmAware{}\%. Informed notes changed \cgxLadImgInformed{}\% and \cgxLadLmInformed{}\%. The gap between the last two rungs is what not knowing the later question costs for these notes. It is measured in changed answers at a fixed storage limit. The last term of Eq.~\ref{eq:staircase} measures a price in bits at a fixed error, and the two correspond by analogy.

A smaller note is useful only if its accuracy can be trusted, so we let a statistical check decide how small a note could be. Within each pair of networks, the rule in Fig.~\ref{fig:learned}C proposed the smallest note whose rate of changed answers on the worst listed question was at or below a preset cutoff on calibration data. The proposal was then tested on new inputs~\cite{Angelopoulos2025}. It was accepted only if the loss of balanced accuracy on the remaining pool was at most 2.0 percentage points on every listed question, with 95\% confidence jointly for all questions and proposals within the pair (Supplementary Proposition~S6). Otherwise, the exact translation was kept (Methods). Every proposed note was accepted. The task-aware notes averaged \cgCifarUnionBytesInt{} bytes in the image setting and \cgWosUnionBytesInt{} bytes between language models. They were \cgCifarSavingsVsScalarIntPct{}\% and \cgWosSavingsVsScalarIntPct{}\% smaller than whole maps stored at equal precision in every entry under the same check (Fig.~\ref{fig:learned}C).

The saving has limits (Supplementary Notes~S11.3, S12 and~S13.4). We also tested a family of whole maps based on Cholesky quantization of network weights~\cite{GPTQ2023,Frantar2022}, with a choice of rank and precision. Against this family, the task-aware notes were \cgResSavingsVsObcPct{}\% smaller at nearly equal worst-case loss, in a separate comparison on articles held in reserve without the finite-pool accuracy check. The public list of questions itself occupies \cgSharedDictBytes{} bytes, which the receiver holds whichever note it uses. With these bytes counted on both sides, the savings are \cgWosTotalDictSavingsPct{}\% to \cgCifarTotalDictSavingsPct{}\% against whole maps at equal precision and \cgResTotalDictSavingsVsObcPct{}\% against Cholesky quantization. The guarantee of the check applies within a pair of networks and its pool of inputs. New pairs and new corpora are outside it.

Take the answers to later questions that task-aware notes changed under the 128-byte cap. The exact translation had been right in \cgCifarFlipAccOverallPct{}\% of these cases in the image setting and in \cgWosFlipAccOverallPct{}\% between language models, with the two sides of each question weighted equally. Changes from right to wrong and from wrong to right therefore nearly cancelled. Balanced accuracy on the later questions fell by \cgCifarFutDeficitPp{} points in the image setting and did not fall between language models (Supplementary Proposition~S5; Supplementary Figs~S4D, S5A and~S5E). In these experiments, the count of changed answers overstated the loss of accuracy, which is why the check bounds accuracy directly.

\subsection{The spectrum forecasts which lists of questions are costly}
\begin{figure}[t]
\centering
\includegraphics[width=\linewidth]{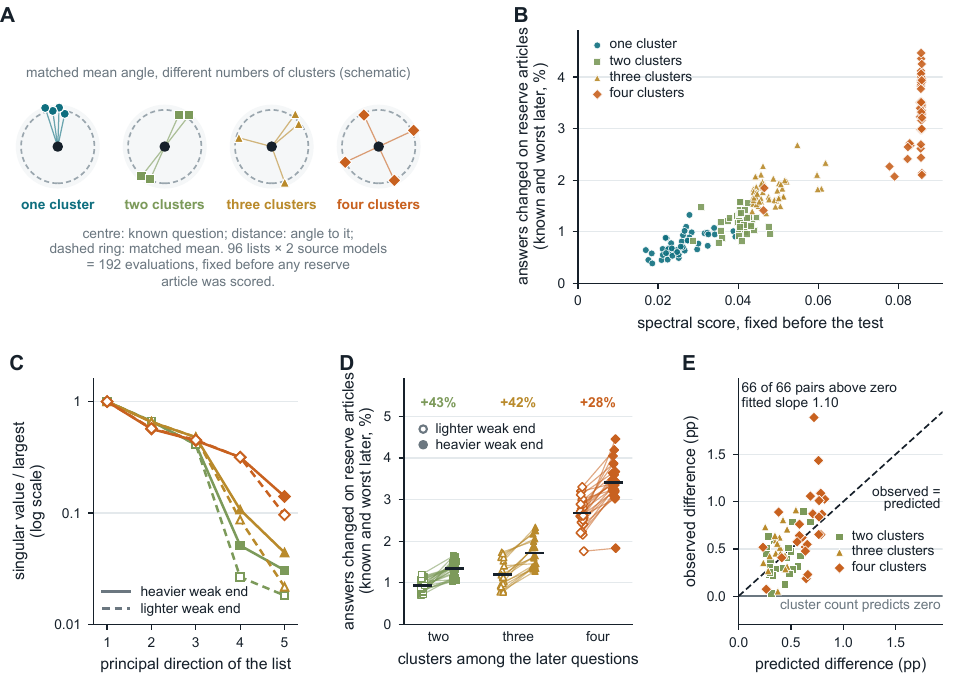}
\caption{\textbf{The spectrum of a list forecasts its cost, and at a fixed number of clusters, the list with the heavier weak end costs more in every matched pair.} All panels use the three language models in their six ordered pairs and the \cgResArticles{} Web of Science articles held in reserve. \textbf{A} Design of the reserve study, drawn schematically. Each list holds one known question (centre) and four later questions (markers). Distance from the centre stands for the angle to the known question, and the dashed ring for the mean angle, which is matched within a quadruple of lists to within \cgResMaxQuadMeanSpreadDeg{} degrees in the receiver's coordinates. Lists differ in how the later questions are spread, from one tight cluster to four separate ones. \textbf{B} Each point is one of the \cgResMenusTotal{} evaluations of a list with a source model. The horizontal axis is the spectral score, computed from the singular values of the whitened question matrix $M_{\mathrm{wh}}$ for a 64-byte cap and fixed before the reserve articles were scored. The vertical axis is the percentage of answers changed when the known question and the later question on which the note does worst are asked equally often, for the note with optional truncation and graded precision (more bits for stronger directions, with ties allowed). Colours and marker shapes identify the kind of list as in A. \textbf{C} to \textbf{E} The pre-specified test with \cgxFcPairs{} matched pairs of lists (Supplementary Note~S14). \textbf{C} Singular values of $M_{\mathrm{wh}}$ relative to the largest, averaged over the lists with the heavier weak end (solid lines, filled markers) and over their partners (dashed lines, open markers), for two, three and four clusters. The leading values are close, and the weak end differs, in the last two values at two and three clusters and in the fifth at four. \textbf{D} Answers changed by the note chosen on calibration data under a 64-byte cap, averaged over the two source models of each list. Each line joins the list with the lighter weak end (open marker) to its partner (filled marker), black bars are means, and numbers give the relative increase of the mean. \textbf{E} Observed difference within each pair against the difference predicted before the test. The dashed line marks agreement, and the grey line the prediction of zero that the number of clusters makes.}
\label{fig:forecast}
\end{figure}

The spectrum of $M_{\mathrm{wh}}$ lists its singular values from largest to smallest, ordering directions by how strongly they affect the question scores. If these strengths stand in for the widths of the region, they should indicate in advance which lists of questions are expensive to serve. We tested this between the language models on \cgResArticles{} Web of Science articles held in reserve, which took no part in fitting, tuning or selection (Supplementary Note~S13). We call this experiment the reserve study. A list here contains one known question and four later ones. Later questions that point in nearly the same direction form a cluster, and the lists have one, two, three or four clusters. Their mean angle to the known question is matched across the four kinds of list in the receiver's coordinates (Fig.~\ref{fig:forecast}A). Before scoring the reserve articles, we fixed the lists, the notes and a spectral score for each of the \cgResMenusTotal{} evaluations (two source models per list). For each way of dividing the available bits among directions, the singular values weight the error from dropping directions and rounding those kept. The spectral score is the smallest predicted error in the numerical question scores under the 64-byte cap.

The outcome of an evaluation is the percentage of answers that its note changed when the known question and the later question on which the note does worst are asked equally often. The score ordered the evaluations closely (Fig.~\ref{fig:forecast}B), and the number of clusters alone ranked them equally well. In regressions fitted after the outcomes were known, the mean cross-validated $R^2$ across the six ordered model pairs was \cgIncPoolDpktRtwo{} for the score and \cgIncPoolTierRtwo{} for the number of clusters alone. As a test of the spectrum, this study is limited. Among four-cluster lists, nearly identical scores accompany different rates of changed answers, as the column of points in Fig.~\ref{fig:forecast}B shows. And the number of clusters, the weak end of the spectrum and other features of the lists varied together. The matched lists differ, for example, by up to \cgResMaxQuadWhSpreadDeg{} degrees in their mean angles in the source's whitened coordinates (Supplementary Notes~S13.1 and~S13.3).

The reserve study also showed which parts of a note are worth their bytes (Supplementary Note~S13.2). Allowing weak directions to be dropped and assigning greater precision to stronger directions lowered the percentage of changed answers under a 64-byte cap from \cgResAllVhUnifPct{}\% to \cgResAllVhVarPct{}\%. With lists of five questions, sending a rotation of the directions that the receiver cannot infer from the list, which is unavoidable on the sphere, did worse than keeping the public directions, which the receiver can recover from the list itself.

A test at a fixed number of clusters separated the shape of the spectrum from the number of clusters (Supplementary Note~S14). Before scoring the new lists on the same articles, we fixed the design and predictions. The test compares \cgxFcPairs{} pairs of lists. The two lists of a pair are built around the same broad questions (the anchors) and therefore have the same number of clusters, which is two, three or four. The four angles to the known question, ordered from smallest to largest, are matched to within one degree in the source's whitened coordinates. Their accuracy, the scale of their scores and the distance of their scores from zero are matched as well. In the selected pairs, the leading singular values were also close, and the spectra differ chiefly among their smaller values (Fig.~\ref{fig:forecast}C). Larger values here make weak directions more costly to drop. For every pair, we fixed a predicted difference in the outcome. The prediction uses the per-row score, a variant of the spectral score that counts bytes assuming one rounding scale per row, and a slope that converts the score into changed answers. Both were worked out after the outcomes of the reserve study were known, and the predictions built on them were then fixed before this test (Methods). The number of clusters, equal within a pair, predicts no difference.

In all \cgxFcPairs{} pairs, the list with the heavier weak end (the higher per-row score for both source models) changed more answers on the reserve articles, with outcomes averaged over the two source models of each list as fixed in advance (Fig.~\ref{fig:forecast}D). The mean difference was \cgxFcMeanDy{} percentage points, against \cgxFcMeanPred{} predicted. A bootstrap that resamples the reserve articles gave a 95\% interval of \cgxFcBootLo{} to \cgxFcBootHi{} points for the mean, conditional on these models, lists and questions. Across pairs, the observed differences followed the predicted ones with a fitted slope of \cgxFcSlope{} (Fig.~\ref{fig:forecast}E). Within one number of clusters, the prediction ordered individual pairs only weakly at two and three clusters and moderately at four (exploratory; Supplementary Note~S14.4).

The result has limits (Supplementary Note~S14.4). The difference between the two lists of a pair was already visible on the calibration data used to choose the notes. Predicting each pair from its calibration difference gave a mean absolute error of \cgxFcMaeCalThree{} points, against \cgxFcMaeRowThree{} for the prediction fixed in advance, in an exploratory comparison. The test therefore supports prediction beyond the number of clusters. Whether the per-row score improves on predictions from calibration data alone remains open. The per-row score does have a practical advantage. It uses the translation, the list and the measurements from the alignment data used to fit the translation (Eq.~\ref{eq:whitened}), so it can be computed before encoding a note or testing its answers. Converting it to a predicted difference still uses the slope from the reserve study. The pairs share questions, models and articles, and the heavier list of each pair was selected by its score and was not assigned at random. The significance test fixed in advance treats the pairs as independent, so we report it in the Supplementary Information and draw no population-level conclusion from it. Finally, the reserve articles and the slope of the prediction had been used in the reserve study. The test is therefore new in its lists, notes and predictions, but not in its articles.

\section{Discussion}
Storing a translation is a bet on its future use. Our model quantifies the storage required to support the translation's future use. With the complexity of the task held fixed, the axes of the region where the next question may lie enter the leading storage cost in order of width. An axis adds nothing to the leading cost until the tolerated error becomes smaller than its width, scaled by the weight of the new question. Knowing the next question turns the leading cost from quadratic to linear in the dimension. Regions that pose equally complex tasks, span the same space and have the same diameter can still differ in price. Between trained language models, the list with the heavier weak end of its spectrum changed more answers than its partner in all \cgxFcPairs{} pairs of a test that held the number of clusters fixed. Calibration data forecast the size of that effect about as well, so what the spectrum adds to calibration remains to be shown.

Our results suggest how to compress a translation between two trained networks. If a list of possible questions can be made public, store what the list can see and discard the rest of the map. Keep the list's own principal directions, drop the weak ones, and give the strong ones more precision. The spectrum helps predict how many answers will change at a given storage limit. A compressed translation is better judged by the accuracy it preserves under a statistical check, because in our experiments the count of changed answers overstated the loss. In the opening experiment, the whole map at eight bits cost half as much again as the tuned note and preserved accuracy on both sets of questions.

The theorem concerns rotations of a sphere, two questions, and a remainder bounded by a constant that depends on the dimension. The experiments use 16-dimensional codes, linear readouts, one family of image networks on a shared backbone, three language models from two families, and finite pools of inputs. Their statistical guarantees hold within a pair of networks. The comparison with Cholesky quantization concerns one strong comparator among many. Both tests used the same reserve articles. We fixed the predictions in advance but did not formally preregister either protocol.

The question of what to keep for uses not yet known is older than machine learning. Related questions arise in collective sensing~\cite{Salahshour2019}, the evolution of signalling~\cite{Salahshour2020}, decisions under limited perception~\cite{SalahshourPerceptual2025} and rational reciprocity~\cite{SalahshourAltruistic2025}. Agents with different coordinate systems~\cite{Salahshour2026gauge} whose needs have outgrown signals built for one task~\cite{Salahshour2026babel} face one joint question about which future distinctions may matter, at what resolution, and what access to the source will remain. The staircase law answers it in the simplest case, in which no access remains. The next tests should repeat the controlled comparison on fresh articles and other model families, and extend it to lists with many more questions than dimensions and to nonlinear readouts. They should also add the option that this study left out, which is to store less and ask again.

Even a question that is never asked can add to the cost of common ground. Even if we knew every question two systems had answered together and how accurately they had done so, we could still be missing a decisive fact about their common ground. In our model, the leading storage cost can grow linearly or quadratically with dimension for exactly the same sequence of questions. The difference lies in which other questions were possible when the translation was stored.

\section{Methods}
\subsection{Model and terminology}
The possible directions $v$ lie in a public $p$-dimensional subspace $L$ orthogonal to the known question $e_1$, with orthonormal basis $e_2,e_3,\ldots,e_{p+1}$. We choose $e_2$ as the centre direction $v_0$, about which the region of possible directions $v$ is symmetric. The allowed region is
\begin{equation}\label{eq:ellipsoid}
\mathcal E(\bm\delta)=\Bigl\{v=tv_0+\sum_{j=3}^{p+1}\eta_j e_j:\ \norm{v}=1,\ t\geq0,\ \sum_{j=3}^{p+1}\Bigl(\frac{\eta_j}{\delta_j}\Bigr)^{2}\leq1\Bigr\}.
\end{equation}
A zero width $\delta_j$ allows no departure along $e_j$, so $\eta_j=0$ and the corresponding term is omitted from the sum. Equal widths $\delta_j=\delta$ give a spherical cap around $v_0$, containing all directions within an angle $\arcsin\delta$ of $v_0$. Widths all equal to one leave the direction free over a hemisphere around $v_0$, and a direction free over the whole sphere has the same leading cost (Supplementary Note~S7). The rotation $R$ is drawn from Haar measure on $\SO(d)$ or $\OO(d)$. Encoders and decoders may be randomized, and the note may depend on a public random seed. The error of a protocol at $v$ averages over $R$, $X$, the question and all randomness, and the note is sufficient if this error is at most $\varepsilon$ for every $v\in\mathcal E(\bm\delta)$. The same law holds if the error is required for every $R$ separately (Supplementary Note~S2).

\subsection{Outline of the proof of Theorem~\texorpdfstring{\ref{thm:staircase}}{1} (staircase law)}
The proof has two halves (Supplementary Notes~S3--S5). A covering argument, in the tradition of metric-entropy estimates for spaces of orthonormal frames~\cite{Szarek1998,Pitaval2014,Riegler2023}, shows that the volume of a small ball of rotations, measured with a distance that weights each direction of the frame by its scale, is bounded above and below by dimension-dependent multiples of a product over the axes. A converse tests any decoder against a fixed mixture of $2p-1$ directions in the region and shows that the rotations a note serves with low error lie in one such ball, so that $2^b$ notes, and hence $2^b$ balls, must hold at least half of the rotations. The law is uniform in that the bounded remainder does not depend on $\varepsilon$, $w$, $\alpha$ or $\bm\delta$.

\subsection{Tests of the angle code}
Rotations in $\SO(d)$ with $d\in\{3,4,8\}$, $p=d-1$, $w=1/2$ and $\alpha=\pi/4$ were encoded as in Proposition~\ref{prop:codec}, packed into bytes, and decoded without fitted parameters. \cgOrthFramesDev{} rotations were used during development, and \cgOrthFramesEval{} for the reported results. Round regions had $\delta\in\{2^{-8},2^{-6},2^{-4},2^{-2},1\}$, and regions with a fixed widest axis had $\delta_j=2^{-\beta(j-3)}$ with $\beta\in\{0,\ldots,4\}$. Errors were computed exactly from angles for a set of $1+2(d-2)$ candidate directions in each region, \cgOrthBankSize{} in eight dimensions. Narrowing a round region from $\delta=1$ to $\delta=1/256$ lowered the mean error on the central pair at 128 bits from \cgOrthIsoCentralGlobalPct{}\% to \cgOrthIsoCentralNarrowPct{}\% (Supplementary Note~S8 and Supplementary Fig.~S1B).

\subsection{Image networks}
Features of a pretrained ResNet-18 with fixed weights~\cite{He2016} for CIFAR-10 images~\cite{Krizhevsky2009} were mapped by small networks trained with AdamW~\cite{Loshchilov2019} to 16-dimensional codes. Translations between independently trained pairs were affine maps fitted by ridge regression, and questions were read out by logistic regression in the receiver's coordinates. In the opening experiment, each question asks for one class against the rest, and results are for the 10,000 official test images. The tuned notes start from the directions that the known questions use and are completed, at larger sizes, with directions of the map. Generic compression to \cgxReuseTunedBytes{} bytes reached \cgxReuseLaterGeneric{}\% on the later questions and \cgxReuseKnownGeneric{}\% on the known ones (Supplementary Note~S10). In the storage study, each of the nine questions separates five classes from the other five, and the pairs used for development are separate from the twelve reported (Supplementary Note~S11).

\subsection{Language models}
Final hidden states of SmolLM2-135M-Instruct~\cite{SmolLM2025}, Qwen2.5-0.5B-Instruct and Qwen2.5-1.5B-Instruct~\cite{Qwen2025} for Web of Science abstracts~\cite{Kowsari2017,WOSdata} were averaged over tokens and projected to 16 dimensions. The \cgWosDevTotal{} articles used were divided into separate sets for fitting, calibration, tuning, the accuracy check and final evaluation, and \cgResArticles{} of them were held in reserve. Unquantized translations reached \cgWosRefBaMeanPct{}\% mean balanced accuracy on nine discipline questions. We report means across the six ordered pairs and give individual values or ranges for selected comparisons. Because the pairs share three models, we compute bootstrap intervals over articles, conditional on the models and the lists (Supplementary Note~S12).

\subsection{Selection, accuracy check and accounting of changed answers}
We applied three selection criteria to each of two candidate families. The rule in Fig.~\ref{fig:learned}C used the highest disagreement rate across questions, with a cutoff tuned on separate development data. Exact hypergeometric bounds then controlled the loss of balanced accuracy on the pool remaining after the check. They hold simultaneously at 95\% confidence over the notes proposed by six selection rules, the nine questions and each class or discipline, with the \cgExactFallbackBytes{}-byte exact translation as fallback (Supplementary Proposition~S6 and Supplementary Notes~S11.3 and~S12). The largest observed loss on any question among accepted notes was \cgCifarMaxDeficitPp{} percentage points on the 4,000 final images and \cgWosMaxDeficitThreePp{} on the 2,450 final articles. The accounting of changed answers rests on an exact identity (Supplementary Proposition~S5).

\subsection{Reserve study}
The lists of questions, the bytes of every note to be compared, the plan for checking question order and the numerical values of the spectral score were fixed before any reserve article was projected or scored. Thirty-two lists per receiving model, in matched quadruples and each evaluated with both source models, give the \cgResMenusTotal{} evaluations. We checked all 24 orders of the four later questions in 96 of the 192 evaluations. We fitted each ordered model pair separately, leaving out one quadruple at a time, and averaged the six cross-validated $R^2$ values. Exploratory analyses developed after the reserve outcomes were known included the baseline using the mean for each cluster count, the per-row score and the cross-validated regressions. The per-row score replaces the approximate byte count of the spectral score with the exact byte count of the per-row-scale format of a note, and its mean cross-validated $R^2$ was \cgIncPoolDrowRtwo{}. An earlier exploratory study on separate articles included 144 multiscale list evaluations and 144 control evaluations (Supplementary Note~S12.3). The analyses fixed before the reserve evaluation are identified in Supplementary Note~S13.

\subsection{Test at a fixed number of clusters}
The pairs were formed by an exhaustive, deterministic search on training, alignment and calibration data with the tolerances of Supplementary Table~S15. Among the pairs with the same anchor questions that met the tolerances, the pair with the largest difference in the per-row score was kept. Each note, capped at 64 bytes, was chosen on calibration data by the rule of the reserve study, and realized lengths were \cgxFcBytesMin{} to \cgxFcBytesMax{} bytes. The prediction for a pair was \cgxFcSlopeRowFrozen{} percentage points of changed answers per unit of difference in the per-row score, a slope fitted on the outcomes of the reserve study. Of the \cgxFcEvals{} selected notes, \cgxFcSharedNotes{} use shared scales, for which the byte count of the per-row score is approximate. An automatic check prevented accidental use of the reserved articles' numerical representations when selecting pairs of question lists. Before the single evaluation, a second implementation reproduced the selected pairs and their notes exactly. The pre-specified analysis was a one-sided sign-flip test of the mean difference over pairs, with outcomes averaged over the two source models. Because the pairs share questions, anchors, models and articles, we take the observed differences and the common-article bootstrap interval as the primary summary and give the test in Supplementary Note~S14.

\section{Data availability}
The \href{https://cave.cs.toronto.edu/kriz/cifar.html}{CIFAR-10 images}~\cite{Krizhevsky2009} and the WOS-46985 collection of scientific abstracts~\cite{Kowsari2017,WOSdata} are publicly available. The aggregate results and instructions for obtaining the datasets and model weights are included in the reproducibility package~\cite{Figshare}.

\section{Code availability}
The reproducibility package~\cite{Figshare} contains the analysis code and the scripts used to generate the figures.

\Needspace{11\baselineskip}
\section{Acknowledgements}
The author acknowledges funding from Deutsche Forschungsgemeinschaft (German Research Foundation) under Germany's Excellence Strategy---EXC 2117--422037984.

The author acknowledges assistance from OpenAI’s ChatGPT and Codex (Astra 6, 6.2 and 6.3) and Anthropic’s Claude Code (Fable 5.2) with literature and data searches, mathematical calculations and derivations, writing code for analysis and plotting, language editing, and suggestions to improve readability. The author has reviewed and approved all AI-assisted material and takes full responsibility for the content of the manuscript.

\section{Author contributions}
M.S. designed and performed the research and wrote the paper.

\section{Competing interests}
The author declares no competing interests.

\Needspace{6\baselineskip}
\pdfbookmark[1]{References}{main.references}

\end{document}